\documentclass[12pt,a4paper]{article}
\usepackage{soul}
\usepackage[
bookmarks=true,
bookmarksnumbered=false,
bookmarksopen=false,
colorlinks=true,
citecolor=blue,
urlcolor=blue,
linkcolor=red,
pdfauthor={Dziewulski, Wozny}]{hyperref}
\usepackage{datetime}
\newdateformat{monthyeardate}{%
	\monthname[\THEMONTH], \THEYEAR}
\usepackage[sort]{natbib}
\usepackage{lettrine}
\usepackage[dvipsnames]{pstricks}
\usepackage{pst-node}
\usepackage{epsfig}
\usepackage{amsmath}
\usepackage{amssymb}
\usepackage{amsthm}
\usepackage{mathrsfs}
\usepackage[top=1in, bottom=1in, left=1in, right=1in]{geometry}
\usepackage{bbm}
\usepackage{enumitem} 
\usepackage{subcaption}
\usepackage[font=small]{caption}
\theoremstyle{definition}

\theoremstyle{plain}
\newtheorem{prop}{Proposition}
\newtheorem{lemma}{Lemma}
\newtheorem{theorem}{Theorem}
\newtheorem{cor}{Corollary}

\newcommand{\fs}{\linespread{1.1} \selectfont}

\theoremstyle{definition}

\definecolor{azureblue}{RGB}{0,150,255}
\definecolor{lightblue}{RGB}{144,213,255}
\definecolor{dgreen}{RGB}{0,128,0}
\definecolor{lightgreen}{RGB}{136,231,136}
\definecolor{vlgreen}{RGB}{173,235,179}
\usepackage[most]{tcolorbox}
\usepackage{cancel}

\title{Lattice structure of the preference space under consistency orderings\thanks{\linespread{1.1} \selectfont%
	{\L}ukasz Woźny thanks NCN grant number 2025/57/B/HS4/00839 for financial support during the writing of this paper.}
}
\author{Pawe\l{} Dziewulski\thanks{\linespread{1.1} \selectfont%
	Department of Economics, University of Sussex, Jubilee Building, Falmer, Brighton BN1 9SL, United Kingdom. Email: \href{mailto: P.K.Dziewulski@sussex.ac.uk}{P.K.Dziewulski@sussex.ac.uk}.} \and 
\L{}ukasz Woźny\thanks{\linespread{1.1} \selectfont%
	Department of Quantitative Economics, SGH Warsaw School of Economics, Poland. Email: \href{mailto: lukasz.wozny@sgh.waw.pl}{lukasz.wozny@sgh.waw.pl}.}
}
\date{\monthyeardate\today}

\begin{document}
\maketitle
\begin{abstract}
\fs
	\noindent The space of preferences endowed with the "more consistent with" partial order is a complete join-lattice, i.e., any of its subsets attains the least upper bound. However, the greatest lower bound may not exist. In contrast, the space of linear (i.e., strict) preferences is a complete sublattice of the space of all preferences. \\
	
\end{abstract}

\section{Introduction}\label{s:intro}

Preferences are fundamental to economic analysis. Equally important, however, is the question of how preferences relate to one another. In many economic environments, we are interested not only in what individuals prefer, but also how similar are their preferences to those of another. Such comparisons arise in a variety of contexts. In models of temptation and self-control, one may wish to compare individuals according to the extent to which their "hot" preferences (system 1) are aligned with their "cold" preferences (system 2), or how their choices under temptation reflect their commitment preferences (see \citealp{GulPesendorfer2001},\citealp{Kahneman2003}, \citealp{DekelLipmanRustichini2009}, \citealp{DekelLipman2012}). In social choice, the relationship between individual preferences is central to understanding the properties of the majority rule and the conditions under which collective decisions are coherent \citep[see][]{Grandmont1978,PuppeSlinko2019}. When studying the formation of other{-}regarding preferences and altruism, one may be interested in how preferences of one individual are reflected in those of another (see \citealp{DziewulskiWozny2026}).

In this paper, we investigate the order-theoretic structure of the space of preferences endowed with the consistency partial ordering. Let $X$ be a set of alternatives and let $\mathscr{P}$ denote the space of all preference relations over $X$, i.e., the set of all irreflexive, complete, and transitive binary relations. Given a preference relation $\unrhd \in \mathscr{P}$ and any $\succeq, \succeq' \; \in \mathscr{P}$, we say that the preference relation $\succeq'$ is \emph{more consistent with} $\unrhd$ than the relation $\succeq$ if, for any $x,x'\in X$, we have
\[
x' \unrhd (\rhd) \; x \text{ and } x' \succeq (\succ) \; x \ \text{ implies } \ x' \succeq' (\succ') \; x.
\]
Thus, a preference is more consistent with the reference ranking $\unrhd$ if it agrees with the latter on a larger set of comparisons. This defines a natural way of identifying which preferences are more aligned with a given benchmark $\unrhd$.

In our main result, we show that the space of all preferences $\mathscr{P}$ endowed with the consistency order is a \emph{complete join-lattice}, in which every collection of preferences admits its least upper bound. However, as its lower bound need not exist, in general, the space $\mathscr{P}$ is \emph{not} a lattice. In fact, we show that $\mathscr{P}$ is a complete lattice if, and only if, the reference preference $\unrhd$ is linear, i.e., consists only of strict comparisons. Moreover, the space of all linear preferences itself constitutes a complete sublattice of $\mathscr{P}$. 

Our results are closely related to \citet{CurelloSinander2026}, who study the preference space under single-crossing dominance, and establish conditions under which it is a complete lattice. The key difference concerns the relation $\unrhd$ that induces the comparison. In the paper above, the relation $\unrhd$ is a \emph{partial order} (a reflexive, antisymmetric, and transitive binary relation), rather than a preference relation as is assumed in our paper. As a result, \citet{CurelloSinander2026} cannot guarantee a (join-)lattice structure of the set of preferences in their setup, unless $\unrhd$ is a \emph{complete} partial order, i.e., a linear order. In such a case, the consistency criteria in both papers and the main results coincide. In this respect, our analysis complements that of \citet{CurelloSinander2026}. 

Our results contribute to the broader literature on lattice theory and its economic applications. Lattice structures provide a powerful framework for studying monotonicity, comparative statics, and the existence of equilibria, stemming from the classical contributions in \citet{Birkhoff1948}, \citet{Tarski1955}, \citet{Topkis78}, and \citet{MilgromShannon94}. The structure of the space of preferences is particularly relevant when economic mechanisms generate transformations of preferences themselves.
An example is provided in the companion paper \citet{DziewulskiWozny2026}, in which we develop an ordinal framework for endogenous preference formation of other-regarding preferences. We investigate existence and comparative statics of preference profiles that emerge as individuals adjust their own preferences in response to the preferences of others. The consistency ordering introduced here provides an ideal order-theoretic structure for establishing the existence of fixed points of such processes and their comparative statics.


\section{Preliminaries}

We begin by introducing the basic definitions and preliminary results.

\subsection{Partially ordered sets and lattices}\label{s:prelims}

Let $A$ be an arbitrary set. The binary relation $\geq_A \; \subseteq A \times A$ is a \emph{partial order} if it satisfies the following three conditions: it is (i) \emph{reflexive}, i.e., we have $a \geq_A a$, for all $a \in A$; (ii) \emph{antisymmetric}, i.e., if $a' \geq_A a$ and $a \geq_A a'$ then $a = a'$, for all $a, a' \in A$; and (iii) \emph{transitive}, i.e., if $a'' \geq_A a'$ and $a' \geq_A a$ then $a'' \geq_A a$, for all $a, a', a'' \in A$.

For any subset $A' \subseteq A$, its \emph{upper bound} is an element $\bar{a}\in A$ such that $\bar{a} \geq_A a'$, for all $a' \in A'$. The \emph{least} upper bound (the \emph{join}) of $A'$, denoted by $\bigvee A'$, is an upper bound of $A'$ that is dominated by all other of its upper bounds, i.e., we have $\bar{a} \geq_A (\bigvee A')$, for all upper bounds $\bar{a}$ of $A'$. Since $\geq_A$ is a partial order, $A'$ admits at most one join. We define {lower bounds} and the {greatest} lower bound (the \emph{meet},  $\bigwedge A'$) analogously.  

The partially ordered set $(A, \geq_A)$ is a \emph{complete join-lattice} if any subset $A' \subseteq A$ admits its join, i.e., we have $\bigvee A' \in A$. The pair is a \emph{complete meet-lattice} if any subset $A' \subseteq A$ admits its meet, i.e., we have $\bigwedge A' \in A$. Finally, the pair $(A, \geq_A)$ is a \emph{complete lattice} if it is both a complete join- and a meet-lattice.

Finally, a \emph{complete sublattice} of a partially ordered set $(A, \geq_A)$ is a set $S \subseteq A$ such that, for any subset $S' \subseteq S$, its join $\bigvee S'$ and meet $\bigwedge S'$ belong to $S$, where both $\bigvee S'$ and $\bigwedge S'$ are defined relatively to the original partially ordered set $(A, \geq_A)$.

\subsection{Spaces of preferences}\label{s:setup}

%
Let $X$ represent the universal space of alternatives. 
By $\mathscr{P}$ we denote the space of \emph{all} preferences over $X$. That is, $\mathscr{P}$ consists of all complete,\footnote{\fs %
	A binary relation $R$ over $X$ is \emph{complete}, if either $x R y$ of $y R x$, for any $x, y \in X$. 
    } 
reflexive, and transitive binary relations over $X$.
For any preference relation $\succeq \; \in \mathscr{P}$, we denote its symmetric and asymmetric parts by $\sim$ and $\succ$, respectively. Whenever we denote a preference relation with $\unrhd$, we represent the symmetric an asymmetric parts by $\bowtie$ and $\rhd$. 

In addition, by $\mathscr{L} \subset \mathscr{P}$ we denote the space of all \emph{linear} (or strict, or \emph{asymmetric}) preference relations. Formally, the set $\mathscr{L}$ consists of preference relations $\succeq \; \in \mathscr{P}$ that satisfy $x' \succeq x$ and $x \succeq x'$ only if $x = x'$.

\subsection{The consistency partial order}
    
We introduce the {consistency ordering} over the space of preferences. 
For any $\unrhd$ and $\succeq, \succeq' \; \in \mathscr{P}$, we say that 
$\succeq'$  is \emph{more consistent with} $\unrhd$ than  $\succeq$, 
if, for any $x, x' \in X$:
    \[
    x' \unrhd (\rhd) \; x  \text{ and }  x' \succeq (\succ) \; x \ \text{ implies } \ x' \succeq' (\succ') \; x.\footnote{\fs %
	Whenever $X$ is finite, the notion of "more consistent with" relation is directly related to the \emph{Kemeny metric} (or \emph{swap distance}) introduced in \cite{Kemeny1959}. The metric $d: \mathscr{P} \times \mathscr{P} \to \mathbb{R}_+$ is given by $d(\succeq, \succeq') := |\succeq' \setminus \succeq | + |\succeq \setminus \succeq' |$, where $|S|$ denotes the cardinality of the set $S$. It is easy to show that $\succeq'$ is more consistent with $\unrhd$ than $\succeq$ only if $d(\unrhd, \succeq') \leq d(\unrhd, \succeq)$.
	}
	\]
In other words, $\succeq'$ agrees more with the relation $\unrhd$, than $\succeq$ agrees with $\unrhd$. Equivalently, this is to say that $(\unrhd \; \cap \succeq) \subseteq (\unrhd \; \cap \succeq')$ and $(\rhd \; \cap \succ) \subseteq (\rhd \; \cap \succ')$. An important property of the above ranking is that it is a \emph{partial order}, as defined in Section \ref{s:prelims}.
	
	\begin{prop}\label{prop:consistency-relation-partial-order}
		For any $\unrhd \in \mathscr{P}$, the "more consistent with $\unrhd$" relation is a partial order.
	\end{prop}

    \begin{proof}
    Clearly, the relation is reflexive. To show that it is antisymmetric, suppose that $\succeq$ is more consistent with $\unrhd$ than $\succeq'$ and vice versa. This is equivalent to $(\unrhd \; \cap \succeq) = (\unrhd \; \cap \succeq')$ and $(\rhd \; \cap \succ) = (\rhd \; \cap \succ')$. Whenever $x' \unrhd x$, then $x' \succeq x$ must be equivalent to $x' \succeq' x$. Otherwise, $(\unrhd \; \cap \succeq) \neq (\unrhd \; \cap \succeq')$. Analogously, if $x \rhd x'$, then $x \succ x'$ must be equivalent to $x \succ' x'$. This suffices to show that $\succeq \; = \; \succeq'$.
	
	To prove transitivity, 
	take any $\succeq, \succeq', \succeq'' \; \in \mathscr{P}$ such that $\succeq''$ is more consistent with $\unrhd$ than $\succeq'$, and $\succeq'$ more than $\succeq$. Then, we have $(\unrhd \; \cap \succeq) \subseteq (\unrhd \; \cap \succeq') \subseteq (\unrhd \; \cap \succeq'')$ and $(\rhd \; \cap \succ) \subseteq (\rhd \; \cap \succ') \subseteq (\rhd \; \cap \succ'')$, implying that $\succeq''$ is more consistent than $\succeq$. 
    \end{proof}

	\begin{figure}[t]
		\centering
		\scalebox{1}{
    \begin{pspicture}(0,-1)(6,7)

        \rput(3,-0.7){\large $z \rhd x \bowtie y$}
		
		\cnodeput[linecolor=white, radius=1](3,6.5){N1}{\hspace{0.5cm}}
		\rput(3,6.5){\footnotesize $z \succ x \sim y$}
		
		\cnodeput[linecolor=white](1,5.3){N2}{\hspace{0.4cm}}
		\rput(1,5.3){\footnotesize $z \succ x \succ y$}

		\cnodeput[linecolor=white](5,5.3){N3}{\hspace{0.4cm}}
		\rput(5,5.3){\footnotesize $z \succ y \succ x$}

        \cnodeput[linecolor=white](1,4.1){N4}{\hspace{0.4cm}}
		\rput(1,4.1){\footnotesize $x \sim z \succ y$}
		
		\cnodeput[linecolor=white](5,4.1){N5}{\hspace{0.4cm}}
		\rput(5,4.1){\footnotesize $y \sim z \succ x$}
		
		\cnodeput[linecolor=white](3,3.5){N6}{\hspace{0.4cm}}
		\rput(3,3.5){\footnotesize $x \sim y \sim z$}

        \cnodeput[linecolor=white](1,2.9){N7}{\hspace{0.4cm}}
		\rput(1,2.9){\footnotesize $x \succ z \succ y$}
        
        \cnodeput[linecolor=white](5,2.9){N8}{\hspace{0.4cm}}
		\rput(5,2.9){\footnotesize $y \succ z \succ x$}

        \cnodeput[linecolor=white](3,2.3){N9}{\hspace{0.4cm}}
		\rput(3,2.3){\footnotesize $x \sim y \succ z$}
        
        \cnodeput[linecolor=white](1,1.7){N10}{\hspace{0.4cm}}
		\rput(1,1.7){\footnotesize $x \succ y \sim z$}
		
        \cnodeput[linecolor=white](5,1.7){N11}{\hspace{0.4cm}}
		\rput(5,1.7){\footnotesize $y \succ x \sim z$}

        \cnodeput[linecolor=white](5,0.5){N12}{\hspace{0.5cm}}
		\rput(5,0.5){\footnotesize $y \succ x \succ z$}
		
        \cnodeput[linecolor=white](1,0.5){N13}{\hspace{0.5cm}}
		\rput(1,0.5){\footnotesize $x \succ y \succ z$}

		\ncline{->}{N2}{N1}
		\ncline{->}{N4}{N2}
		\ncline{->}{N7}{N4}
        \ncline{->}{N10}{N7}
        \ncline{->}{N13}{N10}
        
		\ncline{->}{N3}{N1}
		\ncline{->}{N5}{N3}
		\ncline{->}{N8}{N5}
		\ncline{->}{N11}{N8}
		\ncline{->}{N12}{N11}
		
		\ncline{->}{N6}{N1}
		\ncline{->}{N9}{N6}
		\ncline{->}{N10}{N6}
        \ncline{->}{N11}{N6}
        \ncline{->}{N12}{N9}
        \ncline{->}{N13}{N9}
		
	\end{pspicture}
}
		\hspace{1cm}
		\scalebox{1}{
    \begin{pspicture}(0,-1)(6,7)

  \rput(3,-0.7){\large $x \rhd y \rhd z$}
        
		\cnodeput[linecolor=white](3,6.5){N1}{\hspace{0.5cm}}
		\rput(3,6.5){\footnotesize $x \succ y \succ z$}
		
		\cnodeput[linecolor=white](5,5.5){N2}{\hspace{0.5cm}}
		\rput(5,5.5){\footnotesize $x \succ y \sim z$}
		
		\cnodeput[linecolor=white](1,5.5){N3}{\hspace{0.5cm}}
		\rput(1,5.5){\footnotesize $x \sim y \succ z$}
		
		\cnodeput[linecolor=white](5,4.5){N4}{\hspace{0.4cm}}
		\rput(5,4.5){\footnotesize $x \succ z \succ y$}
		
		\cnodeput[linecolor=white](1,4.5){N5}{\hspace{0.4cm}}
		\rput(1,4.5){\footnotesize $y \succ x \succ z$}

        \cnodeput[linecolor=white](3,3.5){N6}{\hspace{0.4cm}}
		\rput(3,3.5){\footnotesize $x \sim y \sim z$}
        
		\cnodeput[linecolor=white](5,3.5){N7}{\hspace{0.4cm}}
		\rput(5,3.5){\footnotesize $x \sim z \succ y$}
		
		\cnodeput[linecolor=white](1,3.5){N8}{\hspace{0.4cm}}
		\rput(1,3.5){\footnotesize $y \succ x \sim z$}
		
		\cnodeput[linecolor=white](5,2.5){N9}{\hspace{0.4cm}}
		\rput(5,2.5){\footnotesize $z \succ x \succ y$}
		
        \cnodeput[linecolor=white](1,2.5){N10}{\hspace{0.5cm}}
		\rput(1,2.5){\footnotesize $y \succ z \succ x$}

		\cnodeput[linecolor=white](5,1.5){N11}{\hspace{0.5cm}}
		\rput(5,1.5){\footnotesize $z \succ x \sim y$}
		
		\cnodeput[linecolor=white](1,1.5){N12}{\hspace{0.4cm}}
		\rput(1,1.5){\footnotesize $y \sim z \succ x$}

        \cnodeput[linecolor=white](3,0.5){N13}{\hspace{0.5cm}}
		\rput(3,0.5){\footnotesize $z \succ y \succ x$}
		
		\ncline{->}{N3}{N1}
		\ncline{->}{N5}{N3}    
		\ncline{->}{N8}{N5}
		\ncline{->}{N10}{N8}
		\ncline{->}{N12}{N10}
        \ncline{->}{N13}{N12}
		
		\ncline{->}{N2}{N1}
		\ncline{->}{N4}{N2}    
		\ncline{->}{N7}{N4}
		\ncline{->}{N9}{N7}
		\ncline{->}{N11}{N9}
        \ncline{->}{N13}{N11}
		
		\ncline{->}{N11}{N6}
		\ncline{->}{N12}{N6}
        \ncline{->}{N6}{N3}
		\ncline{->}{N6}{N2}

	\end{pspicture}
}
		\caption{\fs The Hasse diagrams for the space of all preferences over $X = \{x,y,z\}$, ordered with respect to the "more consistent with" $z \rhd x \bowtie y$ (left) and $x \rhd y \rhd z$ (right) relations.
		}
		\label{fig:01}
	\end{figure}
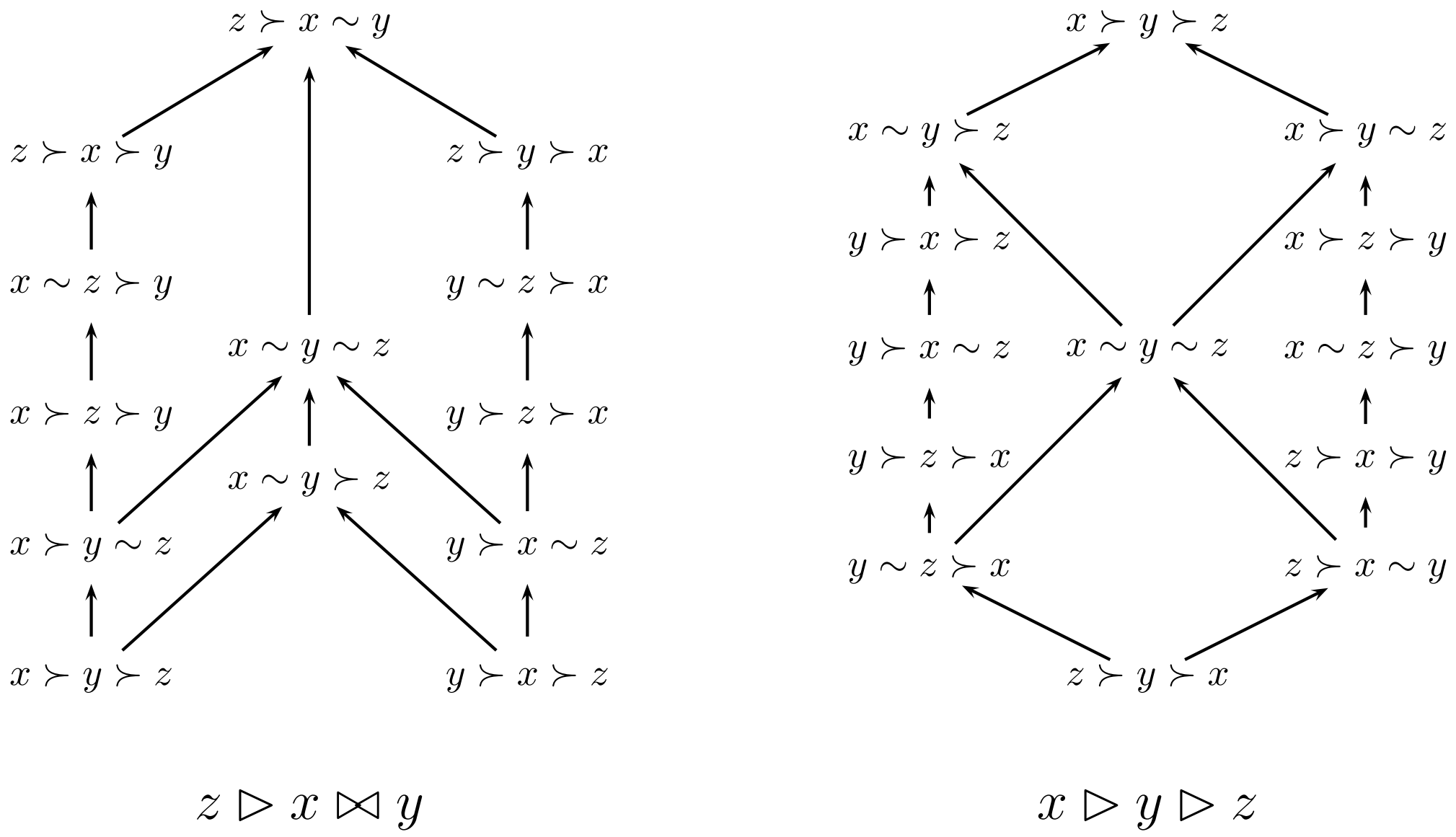
	
	In Figure \ref{fig:01} we depict two Hasse diagrams for the space $\mathscr{P}$ of all preferences over the three-element space $X = \{x, y, z\}$, ordered with respect to the "more consistent with" $z \rhd x \bowtie y$ (left) and $x \rhd y \rhd z$ (right) relations. In the graphs, each node represents a preference relation in $\mathscr{P}$, while the directed edges (arrows) point to the immediate successor with respect to the corresponding partial order, with greater elements placed above the lesser ones. 
	Clearly, the two orderings are different, with $z \succ x \sim y$ and $x \succ y \succ z$ being the greatest in either ranking, respectively.

    Our notion of consistency is closely related to the single-crossing order analysed in \cite{CurelloSinander2026}. There is, however, an important distinction between the two concepts. Whereas the single-crossing order is defined relative to a \emph{partial order} $\unrhd$ on the underlying space $X$, our notion of consistency is defined relative to a \emph{preference relation} $\unrhd$. Since the two types of orders are not comparable, they will induce different structures on the space of preferences, as highlighted in the results that follow. However, the two notions coincide exactly when $\unrhd$ is a linear order (a complete partial order).

\section{The main result}\label{s:main}

Consider the main result of this paper.

\begin{theorem}\label{thm:upper-lattice}
		The space $\mathscr{P}$ of all preferences over $X$, endowed with the "more consistent with $\unrhd$," relation is a complete join-lattice, for any $\unrhd \in \mathscr{P}$.
\end{theorem}
	
In general, the space of preferences ordered in the "more consistent" sense need not be a {lattice}. 
Indeed, consider the example depicted in Figure \ref{fig:01} on the left. Clearly, it is a join-lattice, since any of its subsets admits the least upper bound. However, it is not a meet-lattice, as there are subsets of preference relations that do not admit the greatest lower bound. For example, there is no preference relation that is less consistent with $x \rhd y \bowtie z$ than $x \succ y \succ z$ and $y \succ x \succ z$ simultaneously (see the bottom of the diagram). Hence, the two relations admit \emph{no} lower bound at all.

We devote the reminder of this section to the proof of Theorem \ref{thm:upper-lattice}. Take any $\unrhd \in \mathscr{P}$ and a subset $S \subseteq \mathscr{P}$. In our proof, we explicitly construct the least upper bound $\bigvee S \in \mathscr{P}$ of $S$, with respect to the "more consistent with $\unrhd$" partial order.

We proceed in two steps. First, define the relation $R^*$ as follows: denote $x' R^* x$ if $x' \unrhd x$ and $x' \succeq x$, for some $\succeq \; \in S$. Similarly, define the relation $P^*$ for strict comparisons: let $x' P^* x$ if $x' \rhd x$ and $x' \succ x$, for some $\succeq \; \in S$. Clearly, we have $P^* \subseteq R^*$.
	
Let $R$ denote the transitive closure of $R^*$: we have $x' R x$, whenever there are elements $z^1, \ldots, z^n \in X$ such that $z^1 = x'$, $z^n = x$, and $z^k R^* z^{k+1}$, for all $k = 1, \ldots, n-1$. We denote $x' P x$, whenever $z^k P^* z^{k+1}$, for any $k$. As previously, we have $P \subseteq R$.
Based on the above, define the relation $\succeq^*$ as follows: for any $x, x' \in X$,  we have $x' \succeq^* x$ if either (i)~$x' {R} x$, or (ii)  $x' \succeq x$, for all $\succeq \; \in S$, $x \rhd x'$, and \emph{not} $x P x'$.

In the second step, we show that $\succeq^* \; = \bigvee S$, which is enough to prove the main theorem. We conduct our argument via several lemmas. The first result establishes three important properties of the relations $R$ and $P$.
	
	\begin{lemma}\label{lem:A01}
		For any $x, y, z, \in X$, the following statements are true. \vspace{-0.2cm}
		\begin{itemize}
			\item[(i)] If $x \unrhd y \rhd z$ and $z \succeq y \succ x$, for all $\succeq \; \in S$, then $x R z$ implies either $x R y$ or $y P z$. \vspace{-0.2cm}
			
			\item[(ii)] If $x \rhd y \unrhd z$ and $z \succ y \succeq x$, for all $\succeq \; \in S$, then $x R z$ implies either $x P y$ or $y R z$. \vspace{-0.2cm}
			
			\item[(iii)] If $x \rhd y \rhd z$ and $z \succeq y \succeq x$, for all $\succeq \; \in S$, then $x P z$ implies either $x P y$ or $y P z$.
		\end{itemize}
	\end{lemma}

   Since the proof of this lemma is rather extensive, we postpone it until the appendix. This lemma is instrumental in showing that $\succeq^*$ is a preference relation. 
   
	\begin{lemma}\label{lem:A03}
		$\succeq^* \, \in \mathscr{P}$.
	\end{lemma}
	
	\begin{proof}
		We need to show that $\succeq^*$ is reflexive, complete, and transitive. Since $x R^* x$, for all $x \in X$, the relation $\succeq^*$ is reflexive. To show that it is complete, take any $x, x' \in X$. If either $x R x'$ or $x' R x$, we are done. Alternatively, suppose that neither $x R x'$ nor $x' R x$, hence, neither $x P x'$ nor $x' P x$. This can be true only if $x' \rhd x$ and $x \succ x'$, for all $\succeq \; \in S$, or $x \rhd x'$ and $x' \succ x$, for all $\succeq \; \in S$. Without loss of generality, assume the latter. Then, we have $x' \succ x$, for all $\succeq \; \in S$, $x \rhd x'$, and \emph{not} $x P x'$, which implies $x' \succeq^* x$.
		
		Finally, we prove that $\succeq^*$ is transitive. Suppose that $x \succeq^* y$ and $y \succeq^* z$. Consider three cases. If (1) $x R z$ and $y R z$, then $x R z$, and so $x \succeq^* z$. Alternatively, suppose that (2) $x \succeq y \succeq z$, for all $\succeq \; \in S$, $z \rhd y  \rhd x$, and neither $y P x$ nor $z P y$. We claim that \emph{not} $z P x$. Otherwise, Lemma \ref{lem:A01}(iii) would imply either $zP y$ or $y P x$, yielding a contradiction. As a result, $x \succeq z$, for all $\succeq \; \in S$, $z  \rhd x$, and \emph{not}  $z P x$, implies $x \succeq^* z$.
		
		Finally, suppose that (3) $x R y$ and $y \succeq z$, for all $\succeq \; \in S$, $z  \rhd y$, and \emph{not} $z P y$. Towards contradiction, assume that $x \not\succeq^* z$. By construction of $\succeq^*$, this holds in two instances. Either~(3a) $z P x$, or (3b) $z \succ x$, for all $\succeq \; \in S$, $x \unrhd z$ and \emph{not} $x R z$. Whenever (3a) holds, then $z P x R y$ implies $z P y$, yielding a contradiction. Under (3b), we have $x \unrhd z \rhd y$ and $y \succeq z \succ x$, for all $\succeq \; \in S$. Since $x R y$, Lemma \ref{lem:A01}(i) implies that either $x R z$ or $z P y$, yielding a contradiction. The final case, (3') $y R z$, and $x \succeq y$, for all $\succeq \; \in S$, $y  \rhd x$, and \emph{not} $y P x$, can be proven analogously, by applying Lemma \ref{lem:A01}(ii). Hence, $\succeq^*$ is transitive.
	\end{proof}
	
	In order to prove that $\succeq^*$ is the least upper bound of $S$, we first characterise an arbitrary upper bound of $S$. Consider the following lemma.
	
	\begin{lemma}\label{lem:A04}
		A relation $\succeq \; \in \mathscr{P}$ is an upper bound of $S$ if, and only if, $x' R x$ implies $x' \succeq x$, and $x' P x$ implies $x' \succ x$.
	\end{lemma}
	
	\begin{proof}
		Suppose that $\succeq$ is an upper bound of $S$. Then, $x' \unrhd x$ and $x' \succeq' x$, for some $\succeq' \; \in S$, implies $x' \succeq x$; while $x' \rhd x$ and $x' \succ' x$, for some $\succeq' \; \in S$, implies $x' \succ x$. Equivalently, this is to say that $x' R^* x$ implies $x' \succeq x$, and $x' P^* x$ implies $x' \succ x$. Since $\succeq$ is transitive, the same implications must be preserved for the transitive closures $R$ and $P$.
		
		To show the converse, suppose that $x' R x$ implies $x' \succeq x$, and $x' P x$ implies $x' \succ x$. In particular, $x' R^* x$ implies $x' \succeq x$, and $x' P^* x$ implies $x' \succ x$, which implies that $\succeq$ is more consistent with $\unrhd$ than $\succeq'$, for any $\succeq' \in S$. This completes the proof.
	\end{proof}
	
	The following corollary follows from the construction of $\succeq^*$.
	
	\begin{cor}\label{cor:A05}
		$\succeq^*$ is an upper bound of $S$. 
	\end{cor}
	
	\begin{proof}
		By Lemma \ref{lem:A03}, we know that $\succeq^* \; \in \mathscr{P}$. Since $x'  R x$ implies $x' \succeq^* x$, by construction, it suffices to show that $x' P x$ implies $x' \succ^* x$. Towards contradiction, suppose that $x \succeq^* x'$. If $x R x'$, then it must be that $x \unrhd x'$. However, $x' P x$ requires that $x' \rhd x$, which leads to a contradiction. Alternatively, $x \succeq x'$, for all $\succeq \; \in S$, $x' \rhd x$, and \emph{not} $x' P x$, which directly contradicts that $x' P x$. By Lemma \ref{lem:A04}, $\succeq^*$ is an upper bound of $S$.
	\end{proof}
	
	To conclude the proof of Theorem  \ref{thm:upper-lattice}, it remains to show that $\succeq^*$ is the \emph{least} upper bound of $S$. Take any upper bound $\overline{\succeq}$ of $S$ in $\mathscr{P}$. Suppose that $x' \unrhd x$ and $x' \succeq^* x$. If $x' R x$, then it must be that $x' \overline{\succeq} x$, since $\overline{\succeq}$ is an upper bound of $S$ (by Lemma \ref{lem:A04}). Whenever \emph{not} $x' R x$, then it must be that $x \succ x'$, for all $\succeq \; \in S$ (otherwise, we would have $x' R^* x$). However, $x \succ x'$, for all $\succeq \; \in S$, and \emph{not} $x' R x$, implies $x' \not \succeq^* x$, which yields a contradiction. Analogously, we show that $x' \rhd x$ and $x' \succ^* x$ implies $x' \overline{\succ} x$. Therefore, $\succeq^*$ is dominated by all other upper bounds of $S$, and so $\succeq^* \, = \bigvee S$.

\section{Congruence and sublattices of preferences}\label{s:congruence}

    Although the set of all preferences need not be a complete lattice, there is a general class of its subsets each of which constitutes a complete sublattice of $\mathscr{P}$. Moreover, as we argue below, those subsets are economically relevant. Take any preference relations $\unrhd, \unrhd' \in \mathscr{P}$ and define the corresponding \emph{congruence set} as
    \[
    \mathscr{C} \ := \ \Big\{\succeq \; \in \mathscr{P} : x' \unrhd (\rhd) \; x \text{ and } x' \unrhd' (\rhd') \; x \ \text{ implies } \ x' \succeq (\succ) \; x\Big\}.
    \]
	That is, the set $\mathscr{C}$ consists of all preference relations that are jointly consistent with $\unrhd$ and $\unrhd'$. In the following proposition, we claim that the set $\mathscr{C}$ is a complete lattice.

    \begin{prop}\label{prop:grandmont}
        For any $\unrhd, \unrhd' \in \mathscr{P}$, the corresponding congruence set $\mathscr{C}$ is a complete sublattice of the set of all preferences $\mathscr{P}$ endowed either with the "more consistent with $\unrhd$" and the "more consistent with $\unrhd'$" relation.
    \end{prop}

    Before proving the above result, we argue in the following lemma that, for any preferences $\unrhd, \unrhd'$, the "more consistent with $\unrhd$" and "more consistent with $\unrhd'$" partial orders are opposite to each other over the corresponding congruence set $\mathscr{C}$.

    \begin{lemma}\label{lem:opposite}
        For any $\succeq, \succeq'$ in the congruence set $\mathscr{C}$ induced by $\unrhd, \unrhd' \in \mathscr{P}$, the relation $\succeq$ is more consistent with $\unrhd$ than $\succeq'$ if, and only if, $\succeq'$ is more consistent with $\unrhd'$ than $\succeq$. 
    \end{lemma}
    
    \begin{proof}
        We only prove the implication $(\Rightarrow)$, as the converse is analogous. Suppose that $\succeq$ is more consistent with $\unrhd$ than $\succeq'$. Let $x' \unrhd' x$ and $x' \succeq x$. We need to show that $x' \succeq' x$. Towards contradiction, assume that $x \succ' x'$. Since $\succeq' \; \in \mathscr{C}$, this can be true only if $x \rhd x'$. However, by our initial assumption, $x \rhd x'$ and $x \succ' x'$ would imply $x \succ x'$, yielding a contradiction. We show that $x' \rhd' x$ and $x' \succ x$ implies $x' \succ' x$ analogously.
    \end{proof}

    We proceed with the proof of Proposition \ref{prop:grandmont}.

    \begin{proof}[Proof of Proposition \ref{prop:grandmont}]
        Let $\mathscr{P}$ be endowed with the "more consistent with $\unrhd$" partial order. Take any subset $S \subseteq \mathscr{C}$. We need to show that both $\bigvee S$ and $\bigwedge S$ belong to $\mathscr{C}$. Since $\mathscr{P}$ is a join{-}lattice, we know that $\bigvee S \in \mathscr{P}$. Suppose that $x' \unrhd x$ and $x' \unrhd' x$, hence, we have $x' \succeq x$, for all $\succeq \; \in \mathscr{C}$. Since $\bigvee S$ is an upper bound of $S \subseteq \mathscr{C}$, it must be that $x' (\bigvee S) x$. Similarly, the latter comparison is strict whenever $x' \rhd x$ and $x' \rhd' x$.

        To show that $\bigwedge S \in \mathscr{C}$, note that, by Lemma \ref{lem:opposite}, the preference relation $\bigwedge S$ is the least upper bound of $S$ with respect to "more consistent with $\unrhd'$" partial order. Therefore, by the previous argument, it must be that $\bigwedge S \in \mathscr{C}$.
    \end{proof}

    Our notion of congruence is closely related to, but weaker than, the notion of \emph{intermediate preferences} (or \emph{betweenness}) introduced in \cite{Grandmont1978} (see the definition on page 321 of the paper). Both require that an alternative preferred under both $\unrhd_A$ and $\unrhd_B$ is also preferred under $\succeq$, and that the same implication holds for strict comparisons. However, Grandmont's betweenness requires that, in addition, if an alternative is strictly preferred to another under either $\unrhd_A$ or $\unrhd_B$, while being weakly preferred under the other, then it must be strictly preferred under $\succeq$. Thus, any intermediate preference belongs to the congruence set, but the converse is not true.

	\section{Complete lattice structure of linear orders}\label{s:linear}

    Although we cannot guarantee that the entire space of preferences is a lattice for \emph{any} consistency relation, it is a complete lattice whenever $\mathscr{P}$ is ordered in the "more consistent with $\unrhd$" sense, for some linear order $\unrhd \in \mathscr{L}$. In fact, it is the only case.
	
	\begin{prop}\label{prop:no-lower-lattice}
		The space $\mathscr{P}$ of all preferences over $X$, endowed with the "more consistent with $\unrhd$" relation, for some $\unrhd \in \mathscr{P}$, is a complete lattice if, and only if, $\unrhd \in \mathscr{L}$.
	\end{prop}
    \begin{proof}
    Implication $(\Leftarrow)$ follows from Proposition \ref{prop:grandmont}. Indeed, take any $\unrhd \in \mathscr{L}$ and let $\unrhd' \in \mathscr{L}$ be given by: $x' \unrhd' x$ if, and only if, $x \unrhd x'$. Note that, the corresponding congruence set $\mathscr{C}$ is equal to $\mathscr{P}$. By Proposition \ref{prop:grandmont}, $\mathscr{P}$ is a complete lattice.

    We prove the converse by contradiction. Suppose there is some $x, x' \in X$ such that $x \bowtie x'$. Take any $\succeq, \succeq' \; \in \mathscr{P}$ satisfying $x' \succ x$ and $x \succ' x'$. We argue that there is \emph{no} relation $\succeq^*$ that is dominated by both $\succeq$ and $\succeq'$. 
	Indeed, any such relation would have to satisfy $x' \succ^* x$. Otherwise, we would have $x \unrhd x'$ and $x \succeq^* x'$, while $x' \succ x$, contradicting that $\succeq$ dominates $\succeq^*$. For the same reason, any relation $\succeq^*$ dominated by $\succeq'$ must satisfy $x \succ^* x'$. However, this leads to a contradiction.
    \end{proof}
    
   The space $\mathscr{P}$ is \emph{not} a meet-lattice if, and only if, the relation $\unrhd$ that induces the consistency relation admits indifferences over some alternatives. Recall Figure \ref{fig:01} (on the left). In contrast, any linear order $\unrhd$ induces the lattice structure in the corresponding sense. See Figure \ref{fig:01} (on the right). In fact, the sufficiency part of the previous result is not new, and is implied by the Uniqueness Proposition in \cite{CurelloSinander2026}. Indeed, their single{-}crossing ranking over preferences coincides with our consistency criterion whenever $\unrhd$ is a linear order (a complete partial order).

	One can push the above observation a bit farther and show that the set of all linear preferences over $X$ is a complete sublattice of the space of all preferences $\mathscr{P}$, when endowed with "more consistent with $\unrhd$" order, for some $\unrhd \in \mathscr{L}$. 
    
	\begin{prop}\label{prop:strict-lattice}
		For any $\unrhd \in \mathscr{L}$, the set $\mathscr{L}$ is a complete sublattice of the space $\mathscr{P}$ endowed with the "more consistent with $\unrhd$" relation.
	\end{prop}

    \begin{proof}
    Suppose that $\mathscr{P}$ is ordered with respect to the "more consistent with $\unrhd$" order, for some $\unrhd \in \mathscr{L}$. By Proposition \ref{prop:no-lower-lattice}, $\mathscr{P}$ is a complete lattice. Take any $S \subseteq \mathscr{L}$. We need to show that $\bigvee S \in \mathscr{L}$. Recall the construction of the least upper bound in Section \ref{s:main}. In this case, it must be that $P = R$. This suffices for $\bigvee S$ to be in $\mathscr{L}$. 
	
	To prove that $\bigwedge S \in \mathscr{L}$, recall our previous observation positing that $\bigwedge S$ is equivalent to the least upper bound with respect to the "more consistent with $\unrhd'$" relation, where $\unrhd'$ is given as: $x' \unrhd' x$ if, and only if, $x \unrhd x'$. Therefore, $\bigwedge S$ is linear as well.
    \end{proof}

	\appendix
	\setcounter{equation}{0}
	\renewcommand\theequation{\thesection.\arabic{equation}}
	\section{Appendix}
    
	In this section we prove Lemma \ref{lem:A01}. We begin by proving statement (i) by contradiction. Suppose that the premise of the statement holds, but neither $x R y$ nor $y P z$. Given that $x R z$, there are elements $v^1, \ldots, v^n \in X$ such that $x R^* v^1 R^*  \ldots R^* v^n R^* z$. It suffices to show that $v^n \rhd z$ and $z \succ v^n$, for all $\succeq \; \in S$, since this would contradict that $v^n R^* z$. In fact, we claim that $v^k \unrhd y \rhd z$ and $z \succeq y \succ v^k$, for all $k = 1, \ldots, k$ and $\succeq \; \in S$.
		
		We prove this by induction on $k$. In the base step, take $k = 1$. Note that $xR^* v^1$ implies $y \succ x \succeq v^1$, for some $\succeq \; \in S$. If $y \rhd v^1$, then $y P^* v^1 R z$, contradicting that \emph{not} $y P z$. Therefore, it must be that $v^1 \unrhd y$. If $v^1 \succeq' y$, for some $\succeq' \; \in S$, then $x R^* v^1 R^* y$, contradicting that \emph{not} $x R y$. Hence, we have $v^1 \unrhd y \rhd z$ and $z \succeq y \succ v^1$, for all $\succeq \; \in S$.
		
		For the inductive step, take any $k \geq 1$ and suppose that $v^k \unrhd y \rhd z$ and $z \succeq y \succ v^k$, for all $\succeq \; \in S$. Since $v^k R^* v^{k+1} R z$, one can prove the same property for $k + 1$ by repurposing the argument in the base step with $x$ replaced by $v^k$, and $v^1$ by $v^{k+1}$. Therefore, we conclude that  $v^k \unrhd y \rhd z$ and $z \succeq y \succ v^k$, for all $k = 1, \ldots, k$ and $\succeq \; \in S$.
		
		Statement (ii) can be proven analogously. The proof of part (iii) is similar, although slightly more involved.  As previously, we prove it by contradiction. Suppose that the premise of the statement holds, but neither $x P y$ nor $y P z$. Given that $x Pz$, there are elements $v^1, \ldots, v^n \in X$ such that $x R^* v^1 R^*  \ldots R^* v^n R^* z$, with at least one comparison in $P^*$. We claim that, for any $k$, $x P v^{k}$ implies $v^{k} \unrhd y \rhd z$ and $z \succeq y \succ v^{k}$, for all $\succeq \; \in S$, while  $v^{k} P z$ implies $v^{k} \rhd y \rhd z$ and $z \succeq y \succeq v^{k}$, for all $\succeq \; \in S$.
		
		As previously, we prove this by induction on $k$. In the base step, take $k = 1$. First, suppose that $x P^* v^1$. In particular, it must be that $x \succ v^1$, for some $\succeq \; \in S$, which implies $y \succeq x \succ v^1$. Whenever $y \rhd v^1$, then $y P^* v^1 R z$, contradicting that \emph{not} $y P z$. Hence, it must be that $v^1 \unrhd y$. If $v^1 \succeq' y$, for some $\succeq' \; \in S$, then $x P^* v^1 R^* y$, contradicting that \emph{not} $x P y$. Therefore, it must be that $v^1 \unrhd y \rhd z$ and $z \succeq y \succ v^1$, for all $\succeq \; \in S$.
		
		Next, suppose that $x R^* v^1$, but \emph{not} $x P^* v^1$, hence $v^1 P z$. Since $x R^* v^1$ implies $x \succeq v^1$, for some $\succeq \; \in S$, we obtain $y \succeq x \succeq v^1$. If $y \unrhd v^1$, then $y R^* v^1 P z$, contradicting that \emph{not} $y P z$. Therefore, it must be $v^1 \rhd y$. If $v^1 \succ' y$, for some $\succeq' \; \in S$, then $x R^* v^1 P^* y$, which contradicts that \emph{not} $xPy$. We conclude that $v^1 \rhd y \rhd z$ and $z \succeq y \succeq v^1$, for all $\succeq \; \in S$.
		
		In the inductive step, take any $k \geq 1$ and assume that $x P v^k$ implies $v^k \unrhd y \rhd z$ and $z \succeq y \succ v^k$, for all $\succeq \; \in S$, while $v^k P z$ implies $v^k \rhd y \rhd z$ and $z \succeq y \succeq v^k$, for all $\succeq \; \in S$. 
		First, we show that $x P v^{k+1}$ implies $v^{k+1} \unrhd y \rhd z$ and $z \succeq y \succ v^{k+1}$, for all $\succeq \; \in S$. 
		
		Suppose that $x P v^{k} R^* v^{k+1}$, which implies $y \succ v^k \succeq v^{k+1}$, for some $\succeq \; \in S$. If $y \rhd v^{k+1}$, then $y P^* v^{k+1} R z$, contradicting that \emph{not} $y P z$. Hence, it must be $v^{k+1} \unrhd y$. If $v^{k+1} \succeq' y$, for some $\succeq' \; \in S$, then $x P v^k R^* v^{k+1} R^* y$, which implies $x P y$, yielding a contradiction. Alternatively, let $x R v^k P^* v^{k+1}$, and so $v^k P z$. In this case, we have $y \succeq v^k \succ v^{k+1}$, for some $\succeq \; \in S$. If $y \rhd v^{k+1}$, then $y P^* v^{k+1} R z$, yielding a contradiction, so it must be that $v^{k+1} \unrhd y$. If $v^{k+1} \succeq' y$, for some $\succeq' \; \in S$, then $x R v^k P^* v^{k+1} R^* y$, which contradicts that \emph{not} $x P y$. As required, $x P v^{k+1}$ implies $v^{k+1} \unrhd y \rhd z$ and $z \succeq y \succ v^{k+1}$, for all $\succeq \; \in S$.
		
		Next, we show that $v^{k+1} P z$ implies $v^{k+1} \rhd y \rhd z$ and $z \succeq y \succeq v^{k+1}$, for all $\succeq \; \in S$. In particular, this implies $v^k R^* v^{k+1} P z$, and so $y \succeq v^k \succeq v^{k+1}$, for some $\succeq \; \in S$. If $y \unrhd v^{k+1}$, then $y R^* v^{k+1} P z$, yielding a contradiction. Hence, it must be that $v^{k+1} \rhd y$. Whenever $v^{k+1} \succ' y$, for some $\succeq' \; \in S$, then $x R v^{k+1} P^* y$, yielding a contradiction. Therefore, $v^{k+1} P z$ implies $v^{k+1} \rhd y \rhd z$ and $z \succeq y \succeq v^{k+1}$, for all $\succeq \; \in S$, as required.
		
		We conclude the proof by applying our claim to $k = n$. Whenever $x P v^{n}$, then $v^{n}  \rhd z$ and $z \succ v^{n}$, which contradicts that $v^n R^* z$. Conversely, suppose that $x R v^n$, but not $x P v^n$. Therefore, it must be that $v^n P^* z$. By the claim proven above, we have $v^{n} \rhd z$ and $z \succeq v^{n}$, which contradicts that $v^n P^* z$. Therefore, it must be either $x P y$ or $y P z$.

	
{
    \fs \small
    \addcontentsline{toc}{section}{References}
    \bibliographystyle{ecta}
    \bibliography{refs}
}
	
	
\end{document}